\documentclass[aps,prl,secnumarabic,nobibnotes,twocolumn,superscriptaddress,longbibliography]{revtex4-2}
\usepackage{amsfonts}
\usepackage{mathrsfs}
\usepackage{amsmath}
\usepackage{color}
\usepackage{graphicx}
\usepackage{bm}
\usepackage{amssymb}
\usepackage{xspace}
\usepackage{epstopdf}
\usepackage{dcolumn}
\usepackage{multirow}
\usepackage[colorlinks=true, letterpaper=true, pdfstartview=FitV, linkcolor=blue, citecolor=blue, urlcolor=blue]{hyperref}
\usepackage{wrapfig}

\makeatletter

\newcommand{\Rmnum}[1]{\expandafter\@slowromancap\romannumeral #1@}
\makeatother

\begin{document}
\title{Steep--Flat Interband Geometry for Resonant Nonlinear Photoresponse}

\author{Huanhuan Yang}
\affiliation{Science, Mathematics and Technology (SMT) Cluster, Singapore University of Technology and Design, Singapore 487372}

\author{Xiao Jiang}
\affiliation{Division of Physics and Applied Physics, School of Physical and Mathematical Sciences, Nanyang Technological University, 21 Nanyang Link 637371, Singapore}

\author{Xilong Xu}
\affiliation{Department of Physics, Washington University in St. Louis, St. Louis, Missouri 63130, United States}

\author{Guoqing Chang}
\affiliation{Division of Physics and Applied Physics, School of Physical and Mathematical Sciences, Nanyang Technological University, 21 Nanyang Link 637371, Singapore}

\author{Feng Liu}
\email{ftiger.liu@utah.edu}
\affiliation{Department of Materials Science and Engineering, University of Utah, Salt Lake City, Utah 84112, USA}

\author{Yee Sin Ang}
\email{yeesin\_ang@sutd.edu.sg}
\affiliation{Science, Mathematics and Technology (SMT) Cluster, Singapore University of Technology and Design, Singapore 487372}

\begin{abstract}
{Resonant nonlinear photoresponse requires both abundant interband phase space and transition-energy curvature for directional carrier motion. Conventional parabolic band edges retain the latter, whereas rare double-flat transition edges enhance phase space but suppress the curvature needed for current generation. Herein, we identify strongly anisotropic steep–flat interband geometry as a general way to combine these competing advantages: a near-flat direction supplies resonant phase space, whereas an orthogonal steep direction supplies current-carrying curvature. A $k\cdot p$ theory predicts a dc-field-assisted third-order photocurrent scaling as $\sqrt{\mathcal{A}}$, where $\mathcal{A}$ is the steep–flat curvature anisotropy, and a coupled-chain Lieb-lattice construction provides a microscopic realization. Critically, in altermagnets, the steep–flat geometry occurs in symmetry-related equal-gap spin sectors with mutually rotated optical matrix elements, yielding common-gap, polarization-selective excitation. 
First-principles calculations of monolayer  Mn$_2$WX$_4$ validate the predicted trend and identify  Mn$_2$WS$_4$ as a candidate for strongly spin-polarized nonlinear photocurrent dominated by a single spin channel, favorable for efficient optoelectronic spin-current generation.
}
\end{abstract}

\maketitle
\noindent\textit{\textcolor{blue}{Introduction---}}Band-edge dispersion governs both the phase space for interband excitation and the carrier dynamics that convert excitation into directed current. Ordinary direct-gap semiconductors are typically described near their extrema by parabolic effective-mass or $k\cdot p$ models. The rare opposite limit, a double-flat band edge, strongly suppresses kinetic energy and can promote unusual excitonic and correlation phenomena \cite{PhysRevLett.126.196403,rzdx-3xgj,j9dw-vgb4,Liu2014FlatBandsReview,Leykam2018FlatBand,Peotta2015,Torma2022}. These two limits favor different ingredients of a resonant photocurrent: conventional curvature supports directional carrier motion, whereas double flatness enhances the resonant phase space but removes the transition-energy curvature needed to generate current. Therefore, a useful band-edge design must combine rather than choose between them.

\begin{figure}
\centering
\includegraphics[scale=0.55]{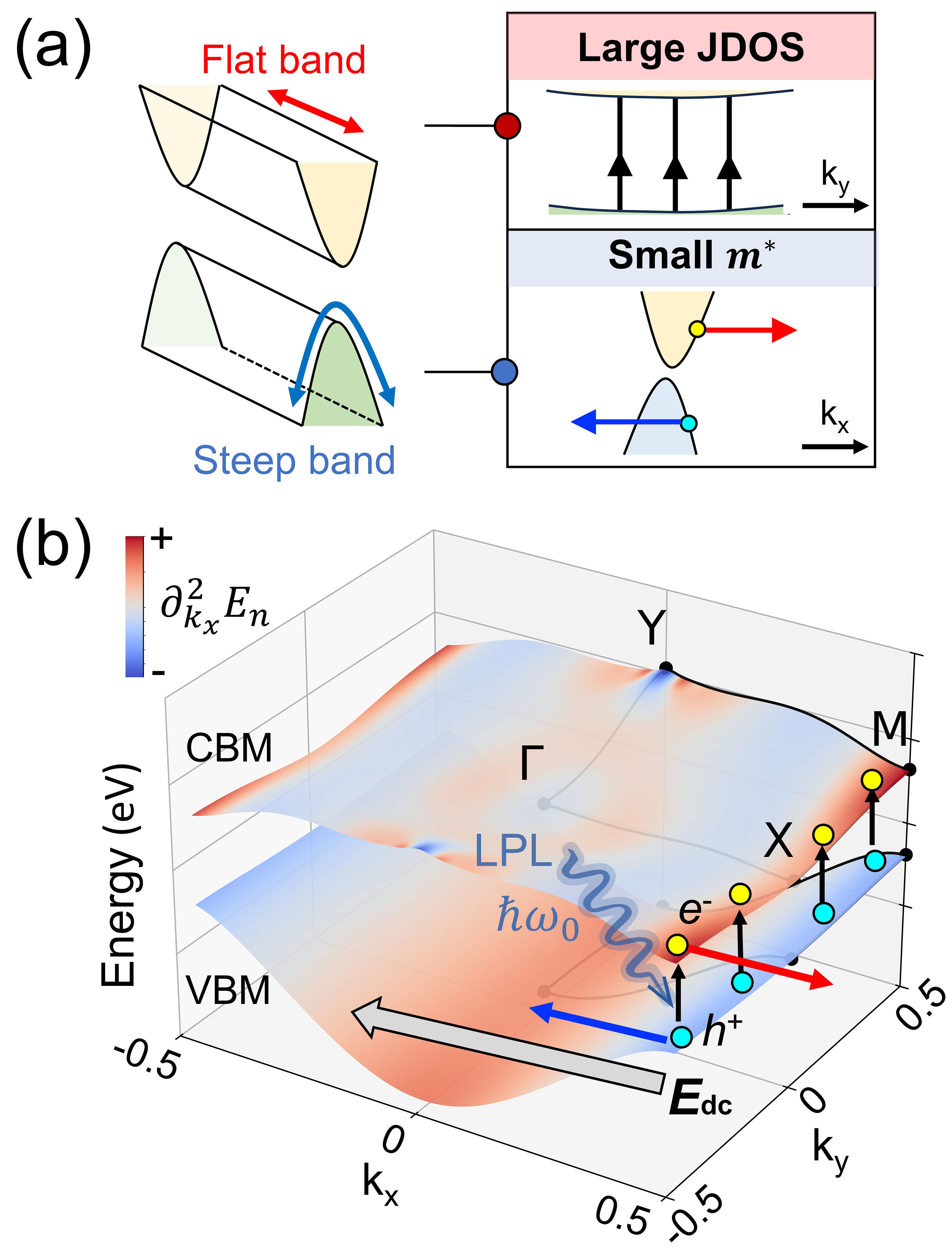}
\caption{
Steep--flat interband concept and its application to third-order spin photocurrent.
(a) Schematic of a generic steep--flat interband transition edge with orthogonal flat and steep directions. (b) Corresponding band-surface illustration of this concept. Expanding the conduction and valence bands around the $M$ point, with $\mathbf q=\mathbf k-\mathbf M$, yields the model of Eq.~\eqref{eq:kp}. The surfaces are colored by $\partial_{k_x}^{2}E_n$, which directly tracks the interband transition curvature in this symmetric two-band illustration; linearly polarized light (LPL) with photon energy $\hbar\omega_0$ excites electron–hole pairs, and $E_{\rm dc}$ is applied along the steep direction.
}
\label{Fig1}
\end{figure}

Here we identify \textit{strongly anisotropic steep--flat interband geometry} as a general band-edge design principle that combines these two limiting advantages [Fig.~\ref{Fig1}(a)]. The transition energy is nearly flat along one momentum direction, supplying an extended resonant phase space, while it remains strongly curved along the orthogonal direction, retaining an efficient current-carrying channel. As a concrete application, a minimal $k\cdot p$ theory predicts that the dc-field-assisted third-order response \cite{PhysRevLett.121.176604,Ahn2022RiemannianGeometry,FeiPRL2026,PhysRevB.100.064301,PhysRevB.99.045121,Morimoto2016TopologicalNonlinearOptics,Fregoso2020Erratum} scales as $\sigma_{xxxx}^{(3)} \propto \sqrt{\mathcal{A}}$, where $\mathcal{A}$ is the steep–flat curvature anisotropy. We then provide a constructive microscopic route: coupling side-decorated one-dimensional flat-band chains produces an anisotropic Lieb lattice in which direct and virtual hybridization generate the steep and flat directions. First-principles calculations across the monolayer Mn$_2$WX$_4$ series validate the predicted trend, establishing the material series as a realization of the design principle rather than merely an isolated enhancement.

Altermagnets (AMs) endow steep–flat geometry with a unique spin functionality. Recent studies have demonstrated spin photocurrents and polarization-dependent spin excitation in AMs~\cite{Dong2025,Weber2026,FeiPRL2026,Gill2026,cqn4-lljy,bzzy-ngcs,5rrq-5g1k}. In our common-gap realization, symmetry-related spin sectors realize orthogonal steep–flat configurations yet share a near-edge optical gap and joint density of states, while possessing mutually rotated interband optical matrix elements. Orthogonal linear polarizations can therefore preferentially excite opposite spin channels without requiring spectrally separated spin pockets or valleys at the optical edge. This common-gap spin selectivity manifests as \textit{hidden spin-selective linear absorption}, which combines with the curvature-sensitive third-order response to generate polarization-controlled, strongly spin-polarized photocurrents. Thus, the altermagnetic realization illustrates how the general steep–flat principle can couple resonant excitation, directional carrier dynamics, and spin selectivity within a common band edge.

\setlength{\abovecaptionskip}{0pt}
\setlength{\belowcaptionskip}{0pt}

\noindent\textit{\textcolor{blue}{Steep--Flat Interband Geometry---}}
We first formulate the steep--flat band edge as a distinct transition-energy geometry, independent of a specific response. As illustrated in Fig.~\ref{Fig1}(a), the near-gap transition energy is nearly flat along one momentum direction while remaining strongly dispersive along the orthogonal direction. A minimal two-band $k\cdot p$ description is
\begin{equation}
H(\mathbf q)
=
P_x q_x \sigma_x
+
P_y q_y \sigma_y
+
\left(
\Delta+B_x q_x^2+B_y q_y^2
\right)\sigma_z ,
\label{eq:kp}
\end{equation}
where $\mathbf q=\mathbf k-\mathbf k_0$ is the momentum measured relative to the band-edge point \(\mathbf k_0\), $\sigma_i$ are the Pauli matrices, $\Delta$ is half of the band gap ($E_g=2\Delta$), $P_x$ and $P_y$ are the directional linear interband-coupling parameters, and $B_x$ and $B_y$ describe the quadratic band dispersion.

Near the band edge, the interband transition energy becomes
\begin{equation}
E_{cv}\simeq E_g+\sum_{i=x,y} C_i q_i^2,
\qquad
C_i=\frac{P_i^2}{\Delta}+2B_i .
\label{eq:curvature}
\end{equation}
Here $C_i$ ($i=x,y$) are the transition-curvature coefficients along the two orthogonal momentum directions. We define the steep--flat anisotropy as $\mathcal A=C_x/C_y$, with $\mathcal A\gg1$ denoting a steep $x$ direction coexisting with a nearly flat $y$ direction. The band surfaces around the $M$ point in Fig.~\ref{Fig1}(b), with $\mathbf q=\mathbf k-\mathbf M$, provide a concrete realization of the same local two-band geometry. The orthogonal flat and steep directions thereby decouple resonant phase space from directional band dynamics.

As a concrete application, we consider the dc-field-assisted third-order photocurrent. The conventional second-order injection current \cite{PhysRevB.61.5337} provides a natural reference: both responses contain the same resonant interband-excitation factor, but differ in the carrier-dynamics term. Writing $J_d^{(3)}=\sigma_{abcd}^{(3)}E_a(\omega)E_b(-\omega)E_c^{\rm dc}$, where $a$,$b$ denote the optical-polarization directions, $c$ the static electric field direction, and $d$ the output-current direction. The second-order injection current is governed by the photoexcited carrier-velocity difference $\Delta v_{nm}^{d}=v_{nn}^{d}-v_{mm}^{d}$ ~\cite{FeiPRL2026,Yang2026AdvSci}. The static field drives the carriers in momentum space and probes its variation, $\partial_{k_c}\Delta v_{nm}^{d}=\partial_{k_d}\partial_{k_c}(E_n-E_m)/\hbar$ [Fig.~\ref{Fig1}(b)]. The additional dc-field vertex therefore converts the velocity contrast of the second-order response into the interband transition-energy curvature of the third-order response. The corresponding third-order contribution under LPL \cite{PhysRevLett.121.176604,FeiPRL2026} is
\begin{equation}
\begin{split}
\sigma_{abcd}^{(3)}
&=
\frac{\pi e^4\tau^2}{\hbar^4\omega^2}
\sum_{mn}\int\frac{d^Dk}{(2\pi)^D}
\, f_{mn} v_{mn}^{a} v_{nm}^{b}
\\
&\quad\times
\partial_{k_d}\partial_{k_c}(E_n-E_m)\,
\delta(\omega_{nm}-\omega).
\end{split}
\label{eq:thirdorder}
\end{equation}
Here $m,n$ label bands, $f_{mn}=f_m-f_n$ is the occupation difference, $v_{mn}^{a}=\langle m|\hat v_a|n\rangle$ is the velocity matrix element, $\hbar\omega_{nm}=E_n-E_m$ is the interband transition energy, $\tau$ is the relaxation time, and $D$ is the dimensionality. Equation~\eqref{eq:thirdorder} shows that a large response requires both a large resonant phase space selected by the $\delta$ function and a large transition-energy curvature. A globally flat transition enhances the former but suppresses the latter. The steep–flat geometry circumvents this competition by assigning the two requirements to orthogonal directions: the flat direction enlarges the resonant phase space, while the steep direction preserves the curvature needed for current generation [Fig.~\ref{Fig1}(b)].

This cooperation is most transparent in the longitudinal $xxxx$ component. With both optical vertices, the dc field, and the output current aligned along the steep $x$ direction, the current-carrying factor is $\kappa_{xx}^{cv}=\partial_{k_x}^{2}E_{cv}\simeq2C_x$. Meanwhile, the full two-dimensional resonant contour of Eq.~\eqref{eq:curvature} contributes the phase-space factor $(C_xC_y)^{-1/2}$, so the nearly flat $y$ direction enhances the resonant phase space even though the current flows along $x$. Combining the optical-transition factor, steep-direction curvature, and transverse resonant phase space gives

\begin{equation}
\sigma_{xxxx}^{(3)}
\propto
\frac{|v_{cv}^{x}|^2}{\omega^2}
\sqrt{\frac{C_x}{C_y}}
\simeq
\frac{P_x^2}{\omega^2}
\sqrt{\mathcal A},
\label{eq:scaling}
\end{equation}
where the last form uses the band-edge relation \(|v_{cv}^x|^2\propto P_x^2/\hbar^2\), with common $\hbar$-dependent factors absorbed into the prefactor.

Equation~\eqref{eq:scaling} also shows that the flat direction need not coincide with the current direction. The $C_y^{-1/2}$ scaling applies within the near-edge parabolic regime; finite broadening, higher-order dispersion, and the finite Brillouin zone regularize the formal $C_y\rightarrow0$ limit. The flat direction therefore need not coincide with the current direction. By contrast, the orthogonal $yyyy$ channel carries the geometric factor $\sqrt{C_y/C_x}$, so that, for comparable optical matrix elements, its response is suppressed in the steep--flat limit. The longitudinal $xxxx$ channel thus provides the most direct manifestation of the cooperative steep--flat geometry. See Fig.~S2 and Sec.~II of the Supplemental Material~\cite{supp} for the detailed $k\cdot p$ derivation and third-order response analysis. Having established the continuum criterion $\mathcal A\gg1$, we next seek its lattice origin.

\setlength{\abovecaptionskip}{0pt}
\setlength{\belowcaptionskip}{0pt}
\begin{figure}[!t]
\centering
\includegraphics[scale=0.75]{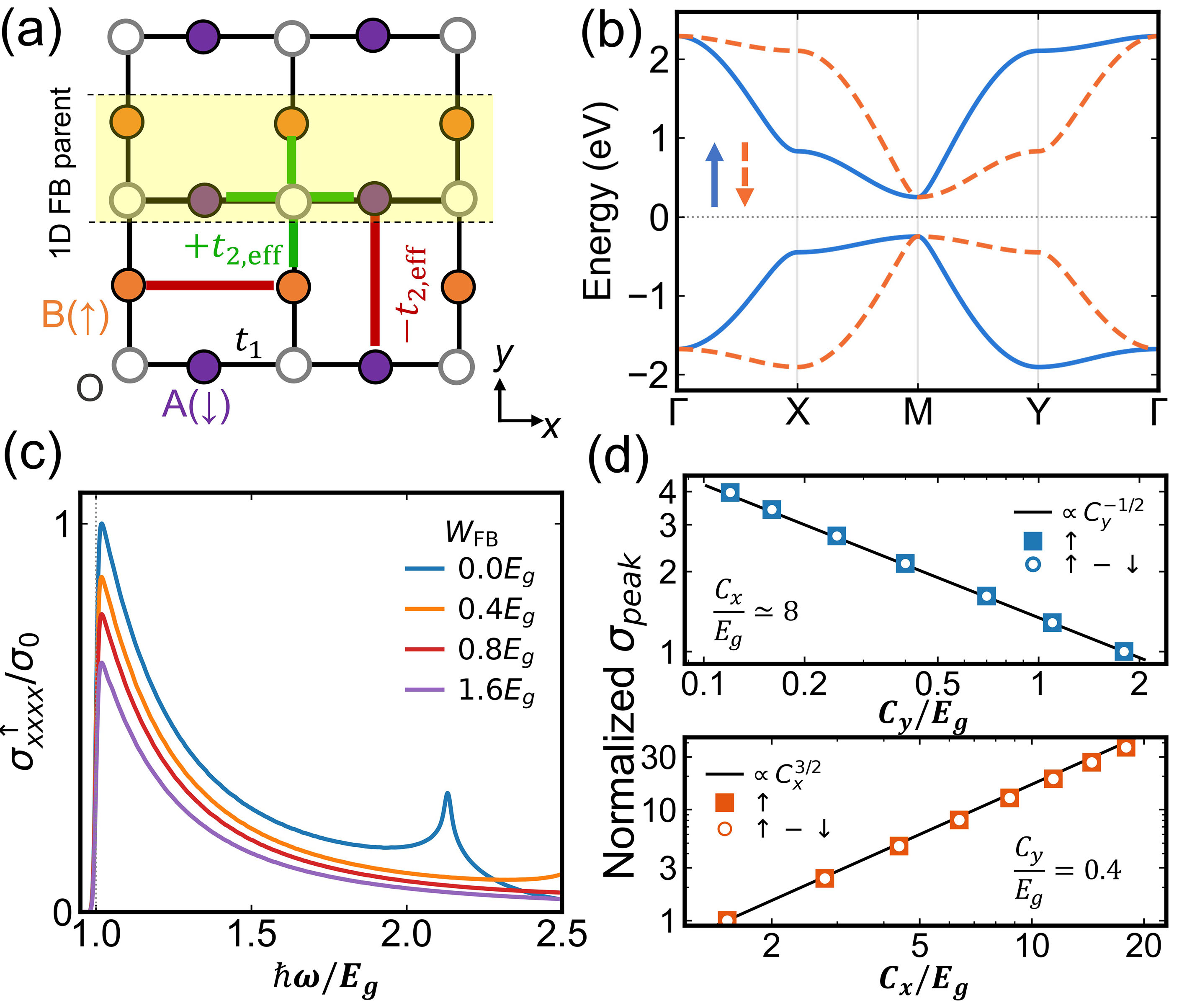} 
\caption{
Coupled-chain realization of steep--flat interband geometry and the resulting third-order spin photoresponse in an anisotropic Lieb lattice.
(a) Three-orbital Lieb lattice obtained by coupling side-decorated flat-band chains; the shaded strip highlights the one-dimensional parent chain. Arrows denote the local magnetic moments on the $A$/$B$ sites; black and colored bonds indicate nearest-neighbor and effective edge-sector hoppings, respectively.
(b) Spin-resolved band structure showing flat $X$--$M$ and steep $M$--$Y$ dispersions for the spin-up sector, with the corresponding directions interchanged for spin down.
(c) Spin-up $\sigma_{xxxx}^{(3)}$ spectra for different flat-band widths $W_{\rm FB}$.
(d) First-peak scaling for the spin-up and spin-difference responses with $C_y$ at fixed $C_x$ (top) and with $C_x$ at fixed $C_y$ (bottom), respectively.
}
\label{Fig2}
\end{figure}

\setlength{\abovecaptionskip}{0pt}
\setlength{\belowcaptionskip}{0pt}
\begin{figure*}[!t]
\includegraphics[width=0.8\textwidth]{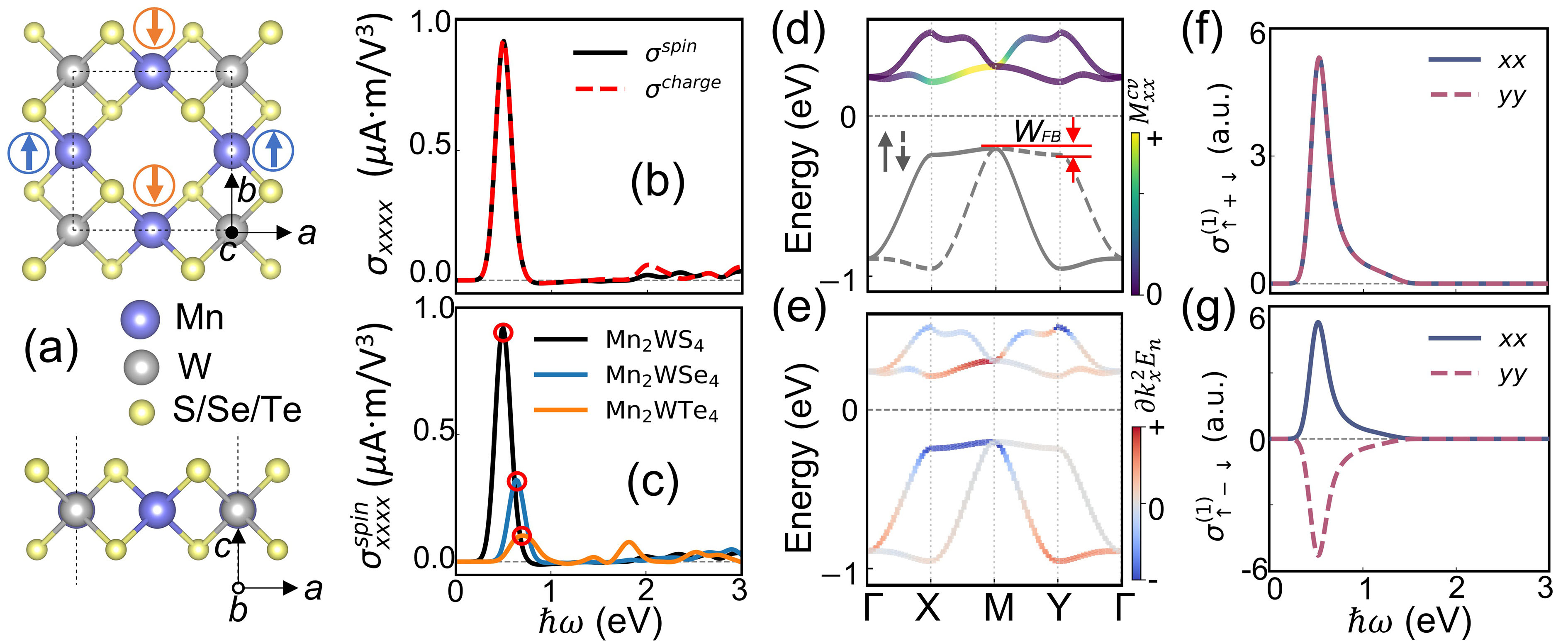}
\caption{
Material trends of steep–flat interband geometry in Mn\(_2\)WX\(_4\) and the resulting third-order photoresponse.
(a) Crystal and magnetic structure of monolayer Mn$_2$WX$_4$ (X= S, Se, Te), with collinear Mn moments along the $z$ axis.
(b) Charge and spin $xxxx$ photocurrents of Mn$_2$WS$_4$.
(c) Spin $xxxx$ photocurrent across the Mn$_2$WX$_4$ series; red circles mark the first resonant peaks.
(d) Representative band structures of  Mn$_2$WS$_4$, projected by the VBM--CBM optical-transition factor $M_{xx}^{cv}$ near the conduction-band edge; $W_{\rm FB}$ denotes the near-edge flat-band width.
(e) Corresponding individual-band curvature $\partial_{k_x}^{2}E_n$, resolving the band contributions to $\kappa_{xx}^{cv}$. (f) Near-edge VBM–CBM-resolved spin-summed linear optical response for $xx$ and $yy$ polarizations. (g) Corresponding unnormalized spin-difference responses.
}
\label{Fig3}
\end{figure*}

\noindent\textit{\textcolor{blue}{Coupled-Chain Design of Steep--Flat Band Edges---}}We construct a lattice realization from a one-dimensional side-decorated chain \cite{Flach2014Detangling, PhysRevLett.116.066402} containing a hub orbital $O$ and two edge orbitals $A$ and $B$ [shaded region in Fig.~\ref{Fig2}(a) and Fig.~S3]. Sublattice imbalance and destructive interference generate an exact flat band with vanishing hub amplitude \cite{Lieb1989,Slot2017,PhysRevB.99.045107,rm6q-k54p}. Coupling neighboring chains through the side orbital converts this parent structure into the three-orbital anisotropic Lieb lattice \cite{PhysRevB.99.125131} of Fig.~\ref{Fig2}(a), providing a direct microscopic route from one-dimensional flat-band physics to a two-dimensional steep–flat geometry.
To capture the material-relevant dispersion, we add staggered exchange fields on the $A/B$ sites and an effective edge-sector term, $d_2(\mathbf{k})=2t_{2,\mathrm{eff}}(\cos k_x-\cos k_y)$. For spin sector $s=\pm1$, $f_x=2t_1\cos(k_x/2)$ and $f_y=2t_1\cos(k_y/2)$, and $\epsilon_A^s=\varepsilon_M+s\Delta_{\rm ex}+d_2(\mathbf{k})$, $\epsilon_B^s=\varepsilon_M-s\Delta_{\rm ex}-d_2(\mathbf{k})$. The spin-block Hamiltonian is therefore
\begin{equation}
H_s(\mathbf{k})=
\begin{pmatrix}
\varepsilon_O & f_x & f_y\\
f_x & \epsilon_A^s & 0\\
f_y & 0 & \epsilon_B^s
\end{pmatrix},
\label{eq:TB}
\end{equation}
where $\Delta_{\rm ex}$ denotes the staggered exchange splitting.

For $s=+1$, the near-gap states at $M$ are formed primarily by the $O$ and $A$ sectors. The $O$--$A$ hybridization is the direct continuation of the chain backbone and varies directly with $k_x$; by contrast, the $k_y$ channel reaches the exchange-separated $B$ sector only virtually. This direct--virtual hierarchy makes the spin-up bands flat along $X$--$M$ and steep along $M$--$Y$, corresponding to a flat $k_y$ direction and a steep $k_x$ direction [Fig.~\ref{Fig2}(b)]. The spin-down sector interchanges the two directions. Expanding the spin-up transition energy near $M$ as $E_{cv}\simeq E_g+C_xq_x^2+C_yq_y^2$, with the lattice constant set to \(a=1\), a low-energy projection gives
\begin{equation}
C_x=
\frac{2t_1^2}{E_g}-t_{2,\mathrm{eff}},
\qquad
C_y=
\frac{t_1^2}{2\Delta_{\rm ex}+E_g}
+t_{2,\mathrm{eff}}.
\label{eq:TBcurvature}
\end{equation}


For the parameter scans below, we choose the $t_{2,\mathrm{eff}}>0$ branch and define the $X-M$ flat-band width as $W_{\mathrm{FB}}=4t_{2,\mathrm{eff}}$. Increasing $W_{\mathrm{FB}}$ reduces $C_x$ and increases $C_y$, thereby weakening the steep–flat anisotropy. Direct along-chain hybridization generates the large $C_x$, whereas the remote-state denominator and residual edge-sector dispersion keep $C_y$ small. This anisotropy is inherited by the nonlinear response: Fig.~S4(a) shows dominant longitudinal components with strongly suppressed mixed components, while increasing $W_{\mathrm{FB}}$ progressively suppresses the leading resonance [Fig.~\ref{Fig2}(c)]. The mapped $k\cdot p$ model reproduces the first TB resonance near the band edge [Fig.~S4(b)]; details are given in Sec. IV of the Supplemental Material \cite{supp}.

At the band edge, the dominant spin-up response scales as
\begin{equation}
\sigma_{xxxx}^{(3),\uparrow}
\propto
\frac{t_1^2}{\omega^2}
\sqrt{\frac{C_x}{C_y}}
=
\frac{t_1^2}{\omega^2}\sqrt{\mathcal{A}}.
\label{eq:TBscaling}
\end{equation}
We define the charge and spin-difference responses as
\(\sigma^{\rm charge}=\sigma^\uparrow+\sigma^\downarrow\) and
\(\sigma^{\rm spin}=\sigma^\uparrow-\sigma^\downarrow\), respectively. The latter is reported throughout in charge-current-equivalent units; the corresponding angular-momentum spin current is \(J_d^{S_z}=(\hbar/2e)(J_d^\uparrow-J_d^\downarrow)\).
To disentangle the flat- and steep-direction contributions, we perform two constrained parameter scans [Fig.~\ref{Fig2}(d)]. In the first, $\Delta_{\rm ex}$ is varied at fixed $t_1$ and $t_{2,\mathrm{eff}}$, changing the separation from the remote $B$ sector and hence the virtual hybridization controlling the $k_y$ dispersion, while leaving the direct near-gap $O$–$A$ hybridization essentially unchanged. Increasing $\Delta_{\rm ex}$ therefore suppresses $C_y$, enlarges the resonant phase space, and yields $\sigma_{\rm peak}^{(3)}\propto C_y^{-1/2}$. In the second scan, $t_1$ is varied while $\Delta_{\rm ex}$ is adjusted to keep $C_y$ fixed. Increasing $t_1$ strengthens the direct near-gap hybridization and increases both $C_x$ and the optical coupling, giving $\sigma_{\rm peak}^{(3)}\propto C_x^{3/2}$, stronger than the fixed-coupling continuum scaling $C_x^{1/2}$. These scans separately probe the flat-direction phase-space and steep-direction curvature enhancements; details are given in Sec.~IV of the Supplemental Material \cite{supp}.

\noindent\textit{\textcolor{blue}{Material Realization in Mn$_2$WX$_4$---}}
We next examine monolayer Mn\(_2\)WX\(_4\) (X= S, Se, Te)~\cite{Xu2026AxialHall,Xu2025Alterpiezoresponse}, which provides a first-principles material series with the required Lieb connectivity [Fig.~\ref{Fig3}(a)]. The W-centered hub and Mn-edge states reproduce the direct and remote hybridization channels of the coupled-chain model, while the compensated magnetic order forms an \(S_4\mathcal{T}\)-type altermagnetic state ~\cite{Libor2022AM,jiang2025metallic,TongzhouAFEAM,Peng2025,Yang2026Nonlinear,Ma2021} with opposite spin splittings along the two orthogonal momentum directions [Fig.~S5]. The minimal TB model represents the centrosymmetric Mn–W skeleton, while inversion symmetry in the real Mn\(_2\)WX\(_4\) monolayers is broken by the chalcogen coordination. Although noncentrosymmetric, the monolayers allow no fully in-plane second-order charge photocurrent by symmetry (see Sec.~VI of the Supplemental Material \cite{supp}). Across the series, the near-edge flat-band width increases from \(W_{\rm FB}=0.04\) eV in Mn\(_2\)WS\(_4\) to 0.15 eV in Mn\(_2\)WSe\(_4\) and 0.27 eV in Mn\(_2\)WTe\(_4\), providing a systematic measure of the progressive loss of flat-direction character. Mn\(_2\)WSe\(_4\) is retained as an intermediate member for tracking this band-geometric evolution; its freestanding harmonic instability is discussed in Fig.~S6.

All spin-resolved optical and nonlinear responses below are evaluated in the non-SOC, spin-conserving limit; including SOC leaves the near-edge steep–flat dispersion of Mn$_2$WS$_4$ essentially unchanged [Fig.~S14]. Figure~\ref{Fig3}(b) shows the linearly polarized $xxxx$ charge and spin photocurrents of Mn$_2$WS$_4$. The two spectra nearly coincide at the dominant low-energy resonance, indicating that the resonant response is dominated by a single spin channel. The resulting third-order photocurrent is therefore strongly spin polarized. Across the material series, using an effective three-dimensional normalization, the dominant $\sigma_{xxxx}^{\rm spin}$ peak decreases systematically from approximately $0.93$ to $0.10~\mu{\rm A\,m/V^3}$ from S to Te [Fig.~\ref{Fig3}(c)], corresponding to a nearly one-order-of-magnitude suppression as the flat-band character is progressively weakened. The corresponding charge-current spectra are shown in Fig.~S7, and the symmetry relations of the third-order tensors are summarized in Sec.~VI of the Supplemental Material \cite{supp}.

To connect the material trend to the coupled-chain mechanism, we decompose the dominant VBM--CBM contribution into its optical and current-carrying factors. For the $xxxx$ channel, the optical-transition factor is $M_{xx}^{cv}=2{\rm Re}[v_{cv}^{x}v_{vc}^{x}]$, while the current-carrying factor is the transition-energy curvature $\kappa_{xx}^{cv}=\partial_{k_x}^{2}(E_c-E_v)$. The VBM--CBM optical-transition factor $M_{xx}^{cv}$ remains finite across the Mn$_2$WX$_4$ series and decreases only moderately from S to Te [Fig.~\ref{Fig3}(d) and Fig.~S8(a,b)]. By contrast, $\kappa_{xx}^{cv}$ decreases much more strongly [Fig.~S8(c)], as resolved into its individual-band curvature contributions in Fig.~\ref{Fig3}(e) and Fig.~S8(d), indicating that the pronounced suppression of the third-order photocurrent is primarily associated with the loss of the steep-direction curvature rather than the optical-transition strength.

The spin-resolved optical matrix elements reveal an additional optical feature of the altermagnetic band edge. Near the band edge, $M_{xx}^{cv}$ is dominated by one spin sector [Fig.~\ref{Fig3}(d)], whereas the symmetry-related $M_{yy}^{cv}$ selects the opposite spin sector [Fig.~S11(a)]. Because the two spin sectors possess symmetry-related near-edge JDOS, the polarization-dependent spin selectivity originates from these mutually rotated optical matrix elements rather than from different near-edge optical phase spaces. Within this spin-conserving treatment, $x$- and $y$-polarized light preferentially excite opposite spin sectors in the direct VBM–CBM near-edge window, while the spin-summed linear optical response remains nearly isotropic [Fig.~\ref{Fig3}(f)]. The corresponding unnormalized spin-difference response reveals the hidden spin selectivity [Fig.~\ref{Fig3}(g)]; the individual near-edge and full-interband spectra are shown in Fig.~S12 and Fig.~S13, respectively.

The coupled-chain model captures the microscopic origin of this spin selectivity. Evaluating the optical velocity from the full three-band Hamiltonian yields the general near-edge expression given in Sec.~VII of the Supplemental Material \cite{supp}. In the large-exchange regime $E_g\ll2\Delta_{\rm ex}$, it reduces to
\begin{equation}
\frac{\sigma_{yy}^{(1),\uparrow}}
{\sigma_{xx}^{(1),\uparrow}}
\simeq
\frac{\sigma_{xx}^{(1),\downarrow}}
{\sigma_{yy}^{(1),\downarrow}}
\simeq
\frac{1}{2}\frac{C_y}{C_x}
\left(
\frac{\hbar\omega-E_g}{E_g}
\right)^2
\ll 1 .
\label{eq:spin_absorption}
\end{equation}
Thus, the dominant polarization channel is interchanged between the two spin sectors, while the weak channel remains strongly suppressed near the absorption edge. The hidden spin selectivity originates from the same direct–virtual hybridization hierarchy underlying the steep–flat band edge.

\begin{figure}[t]
\centering
\includegraphics[width=\columnwidth]{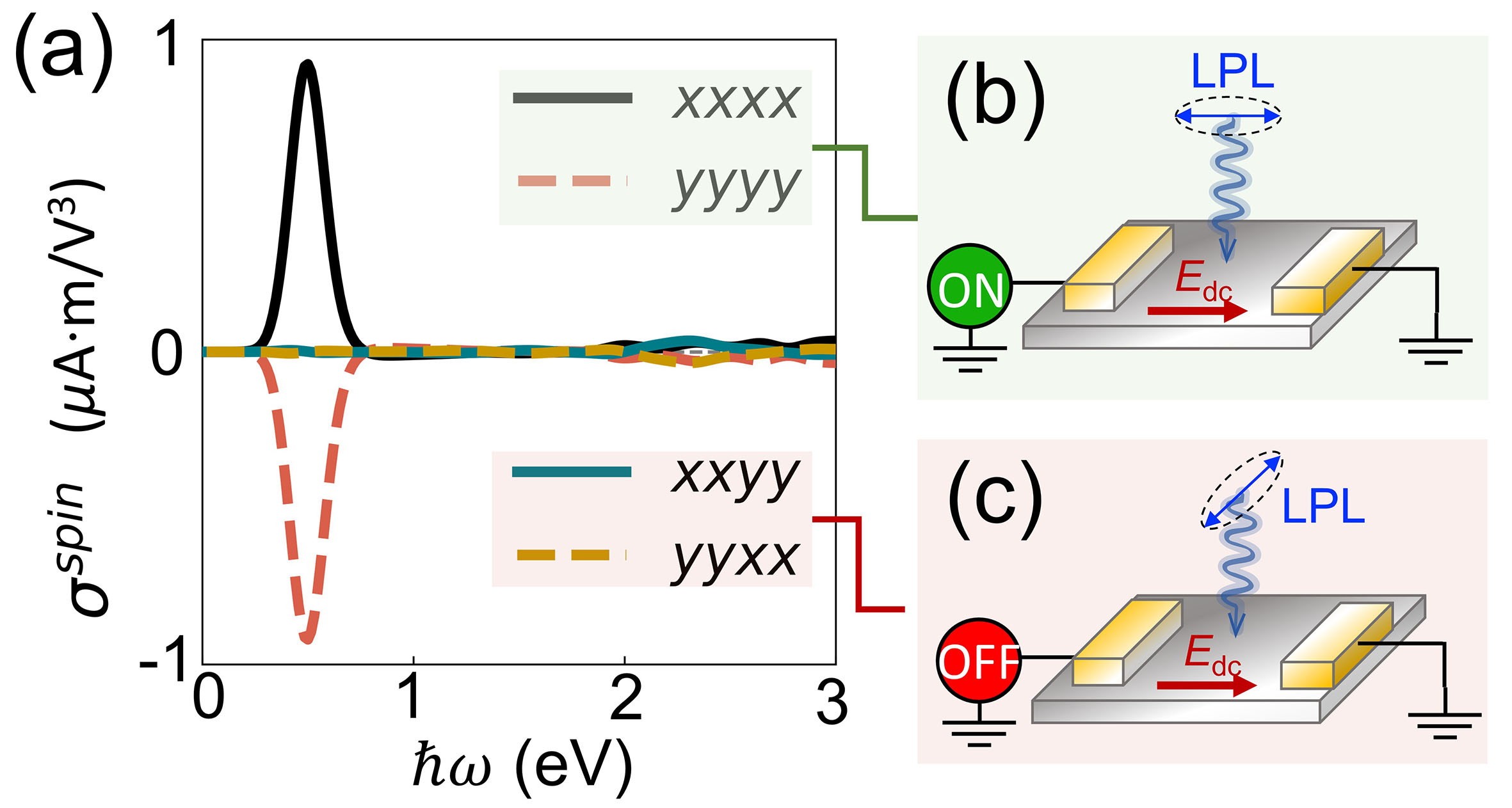}
\caption{
Optoelectronic control of the steep--flat-enhanced third-order spin photoresponse in Mn$_2$WS$_4$. (a) Tensor-resolved spin photocurrent spectra. The longitudinal $xxxx$ and $yyyy$ components dominate the low-energy response with opposite signs, whereas the mixed $xxyy$ and $yyxx$ components are strongly suppressed. (b) ON configuration with LPL polarization parallel to $E_{\rm dc}$, selecting a dominant longitudinal channel. (c) OFF configuration with LPL polarization perpendicular to $E_{\rm dc}$, selecting a weak mixed channel. For $E_{\rm dc}\parallel x$, (b) and (c) correspond to the $xxxx$ and $yyxx$ channels, respectively.}
\label{Fig4}
\end{figure}

\noindent\textit{\textcolor{blue}{Optoelectronic Control of the Spin Photocurrent---}}Strong tensor anisotropy can provide a powerful means of controlling nonlinear optical responses through light polarization~\cite{Wu2017TaAs}. More broadly, polarization-dependent and spin-related photocurrents can be manipulated through light polarization, electrical control, or reversal of crystal polarization and the associated spin texture~\cite{McIver2012,Yuan2014,Naruse2026CPGE,Li2021BPVE,Connelly2024}. Here, the pronounced tensor anisotropy enables optoelectronic control of the third-order photoresponse. As shown in Fig.~\ref{Fig4}(a), the longitudinal components dominate and satisfy $\sigma_{xxxx}^{\rm spin}=-\sigma_{yyyy}^{\rm spin}$, consistent with the $S_4\mathcal{T}$-type altermagnetic symmetry~\cite{Liunature2026,SSGQihang}, whereas the mixed components $\sigma_{xxyy}^{\rm spin}$ and $\sigma_{yyxx}^{\rm spin}$ are strongly suppressed. This hierarchy reflects the steep--flat geometry together with the spin- and orbital-selective optical matrix elements: the longitudinal channels exploit the enlarged resonant phase space supplied by the flat direction while sampling the large current-carrying curvature along the orthogonal steep direction. The same tensor hierarchy persists in Mn$_2$WSe$_4$ and Mn$_2$WTe$_4$, but becomes progressively less pronounced as the flat-band width increases and the steep--flat character weakens (Fig.~S15). This material evolution directly links the efficiency of polarization- and field-selective control to the underlying band geometry, identifying Mn$_2$WS$_4$ as the most favorable member of the series for tensor-selective spin-current conversion.

This tensor hierarchy enables a simple polarization-controlled switching scheme. When the LPL polarization is parallel to $E_{\rm dc}$, a dominant longitudinal channel is selected, defining the ON state [Fig.~\ref{Fig4}(b)]. Rotating the optical polarization by $90^\circ$ at fixed $E_{\rm dc}$ selects a weak mixed channel and switches the response to the OFF state [Fig.~\ref{Fig4}(c)]. For example, with $E_{\rm dc}\parallel x$, the two configurations correspond to the $xxxx$ and $yyxx$ channels, respectively. Rotating both the optical polarization and $E_{\rm dc}$ accesses the symmetry-related $yyyy$ channel and reverses the spin-current sign.

In summary, we establish steep--flat interband edges as a band-geometry design principle that separates the phase-space requirement for resonant photoexcitation from the curvature requirement for directional carrier response. In altermagnets, this geometry further combines with symmetry-related, spin-selective optical matrix elements to produce hidden spin-selective absorption and strongly anisotropic spin photocurrents at a common near-edge optical gap. The coupled-chain construction and Mn$_2$WX$_4$ calculations provide microscopic and material realizations of this principle. More broadly, our results show that resonant excitation, optical selectivity, and carrier dynamics can be engineered as distinct yet cooperating ingredients, providing a general route to spin-selective nonlinear optoelectronics.

\noindent\textit{\textcolor{blue}{Acknowledgments---}}We are grateful to Prof. Li Yang (Washington University in St. Louis) for insightful discussions and constructive comments on the manuscript. This work is supported by the Singapore Ministry of Education (MOE) Academic Research (AcRF) Tier 2 grant under the award number MOE-T2EP50125-0019. Y.S.A. acknowledges the support from the Kwan Im Thong Hood Cho Temple Early Career Chair Professorship. F.L. acknowledges the
support from National Science Foundation of U.S.A. (No. 2326228). X.J. and G.C. are supported by the National Research Foundation, Singapore, under its Fellowship Award (No. NRFNRFF13-2021-0010) and its Competitive Research Programme (NRF-CRP32-2024-0003).

\bibliography{manuscript}
\end{document}